\documentclass{iopjournal}
\usepackage[square,numbers]{natbib}
\usepackage{amsmath}

\begin{document}


\title{Impact of profile effects on yield ratios from shock driven DT$^{3}$He-gas-filled inertial confinement fusion implosions}

\author{M. Gatu Johnson$^{1,*}$\orcid{0000-0002-2383-1275}, B. Appelbe$^2$\orcid{0000-0003-4781-7010}, C. Forrest$^3$\orcid{0000-0002-6288-322X}, N. Kabadi$^3$\orcid{0000-0002-7315-3636}, C. Yeamans$^4$\orcid{0000-0002-6408-638X}, A. Zylstra$^{1,\chi}$\orcid{0000-0003-0489-7479} and J. Frenje$^{1}$\orcid{0000-0001-6846-0378}}

\affil{$^1$Plasma Science and Fusion Center, Massachusetts Institute of Technology, Cambridge, MA 02139, USA}

\affil{$^2$Centre for Inertial Fusion Studies, The Blackett Lab., Imperial College, London SW7 2AZ, UK}

\affil{$^3$ Laboratory for Laser Energetics, University of Rochester, Rochester, NY 14623, USA}

\affil{$^4$ Lawrence Livermore National Laboratory, Livermore, CA 94551-0808, USA}

\affil{$^\chi$ Now at Pacific Fusion}

\affil{$^*$Author to whom any correspondence should be addressed.}

\email{gatu@psfc.mit.edu}


\begin{abstract}
Hydrodynamic profile effects represent the impact of spatially and temporally varying implosion ion temperature (T$_{ion}$) and density on nuclear reaction yields from an inertial confinement fusion (ICF) implosion. If the ratio of reactivities of two reactions is a strong function of T$_{ion}$, then one reaction will be weighted towards spatial/temporal regions of the implosion with higher T$_{ion}$ than the other. This will significantly affect attempts to infer impact of non-hydrodynamic effects and/or an unknown reactivity relative to a known reactivity from yield ratios measured from ICF implosions, both of which represent research directions of interest in the ICF field. In this paper, the impact of hydrodynamic profile effects on yield ratios from shock-driven DT$^{3}$He-gas-filled implosions is assessed by interrogating a set of 1D radiation-hydrodynamic simulations using the code HYADES. The effect is expected to be larger for pairs of reactions with rapidly vs slowly varying reactivity ratio with T$_{ion}$; this is consistently observed. A simple model for correcting for profile effects based on measured data is developed and tested, and found to perform well for all but the D$^3$He-to-DT yield ratio for the implosion with the largest HYADES-simulated T$_{ion}$ variance. Comparison to data from DT$^{3}$He-gas-filled implosions at the OMEGA laser suggests that more than hydrodynamic profiles effects are at play in these implosions. This work defines a path forward for efforts to deduce impact of non-hydrodynamic effects from ICF implosions, relevant for scaling toward inertial fusion energy, as well as for efforts to use the ICF platform to measure nuclear astrophysics-relevant unknown reactivities relative to those of well-known reference reactions. 
\end{abstract}

\section{Introduction}\label{sec1}
Measurement of ratios of yields from two (or more) fusion reactions from inertial confinement fusion (ICF) implosions have been invoked as a means of shedding light on impact of non-hydrodynamic (see, e.g., ~\cite{Rygg2007,Forrest2017,Kim2021,KabadiDecoupling2021,GatuJohnson2024}) and flow ~\cite{GatuJohnson2016} effects in such experiments. These studies rely on the assumption that the relative yields of two ion populations in equilibrium with each other and following Maxwellian ion velocity distributions should predictably depend on the ion temperature (T$_{ion}$) of the plasma under study. Following the same assumption, yield ratio measurements have been used to infer the unknown reactivity for one reaction relative to a reference reaction with known reactivity; based on the inferred reactivity, the astrophysical S-factor for the nuclear reaction under study can then be calculated ~\cite{Zylstra2016,Casey2017,Zylstra2020,Mohamed2022}. This technique is also proposed as the enabling method for the first-ever laboratory measurements of plasma screening ~\cite{CaseyFrontPhys2023}.

Mathematically, the total number of fusion reactions between two ion populations \textit{i} and \textit{j}, typically referred to as the yield (Y$_{ij}$), is obtained by integrating the product of the two reactant number densities \textit{n} and the T$_{ion}$-dependent reactivity of the reaction, $<$$\sigma$v(T$_{ion}$)$>$$_{ij}$, over space \textit{V} and time \textit{t}:

\begin{equation}
Y_{ij} = \iint \frac{n_{i}n_{j}}{\delta_{ij}+1} <\sigma v(T_{ion})>_{ij} dVdt.
\label{eq1}
\end{equation}

Assuming that both the densities and T$_{ion}$, hence $<$$\sigma$v$>$$_{ij}$, are constant in space in time leads to the \textit{'0D model'} for inferring an unknown target reactivity from the measured yield of the target reaction relative to a reference reaction with known reactivity:

\begin{equation}
\frac{Y_{ij}}{Y_{kl}} = \frac{\frac{n_{i}n_{j}}{\delta_{ij}+1} <\sigma v(T_{ion})>_{ij}}{\frac{n_{k}n_{l}}{\delta_{kl}+1} <\sigma v(T_{ion})>_{kl}}.
\label{eq2}
\end{equation}

\begin{figure}
 \centering
        \includegraphics[width=1.0\textwidth]{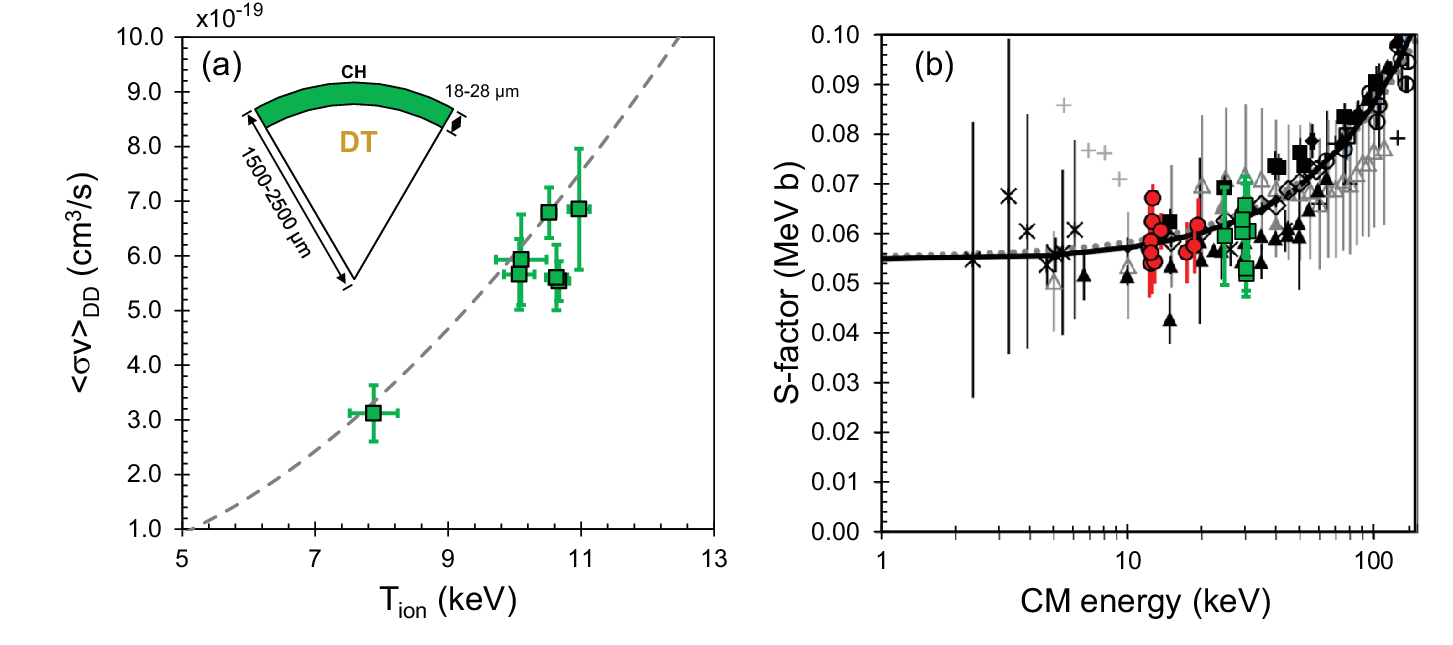}
 \caption{(a) DD reactivity for a set of DT-gas-filled, thin plastic shell NIF implosions (pie chart shown in inset) as inferred from the measured DT-to-DD yield ratio at the measured DT T$_{ion}$ using the \textit{0Dmodel} (Eq. ~\ref{eq2}) with the DT reactivity as given by Bosch and Hale ~\cite{BoschHale1992}. (b) The DD reaction S-factor calculated from the reactivities in (a) using the method described in Ref. ~\cite{Casey2017} (green), overlaid on accelerator results (black) and the S-factor from compressive NIF implosions as calculated in Ref. ~\cite{Casey2017} using the same method (red). Good agreement with expected is seen for both implosion types. The compilation of accelerator data is reproduced from Ref. ~\cite{Casey2017}.} 
\label{fig1}
\end{figure}

Earlier work has demonstrated successful inference of the reactivity for reactions between two deuterons (DD) relative to deuterium-tritium (DT) using the \textit{0D model}, as well as the S-factor inferred from that reactivity, in compressive implosions at the National Ignition Facility (NIF) ~\cite{Casey2017}. Fig. ~\ref{fig1} shows the reactivity for DD inferred relative to DT for shock-driven ICF polar direct drive exploding pusher ~\cite{Whitley2021} implosions ~\cite{Yeamans2021} at the NIF ~\cite{VanWonterghem2016} compared to the standard adopted Bosch-Hale reactivity parameterization ~\cite{BoschHale1992}. These experiments used plastic shells ranging in diameter from 3-5 mm and thickness from 18-28 $\mu$m, filled with 6-8 atm DT gas and imploded with 0.5-1.8 MJ laser energy. Also shown in Fig. ~\ref{fig1} is the S-factor inferred from these reactivities, compared to accelerator measurements and the earlier compressive ICF measurements of the DD S-factor ~\cite{Casey2017}. Good agreement with expected is seen.

\begin{figure}
 \centering
        \includegraphics[width=1.0\textwidth]{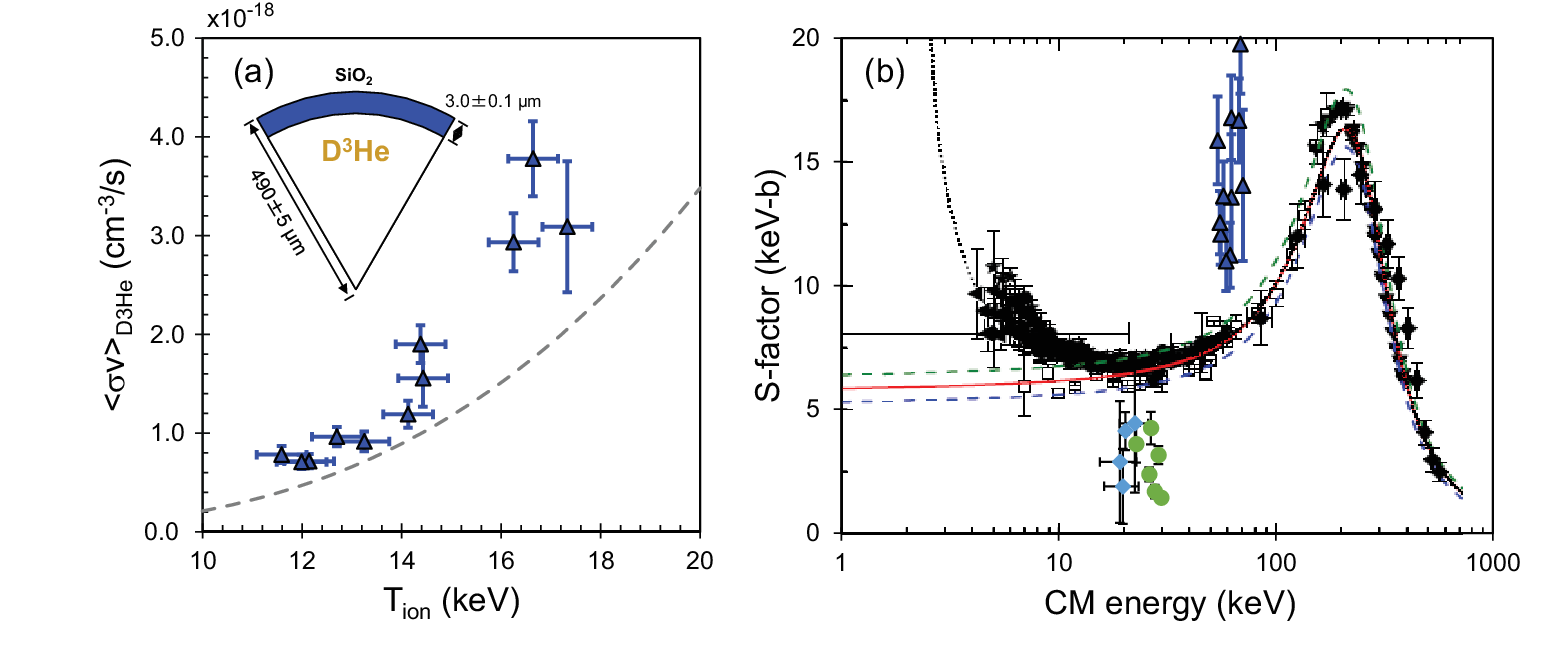}
 \caption{(a) D$^{3}$He reactivity for a set of DT$^{3}$He-gas-filled, thin glass shell OMEGA implosions (pie chart shown in inset) as inferred from the measured DT-to-D$^{3}$He yield ratio at the measured DT T$_{ion}$ using the \textit{0Dmodel} (Eq. ~\ref{eq2}) with the DT reactivity as given by Bosch and Hale ~\cite{BoschHale1992}. (The implosions are described in detail in Sec. ~\ref{sec2}.) (b) The D$^{3}$He reaction S-factor calculated from the reactivities in (a) using the method described in Ref. ~\cite{Casey2017} (blue), overlaid on accelerator results reproduced from Ref. ~\cite{Xu2013} (black) and the S-factor from compressive OMEGA and NIF implosions from Ref. ~\cite{KabadiThesis2022} using the same method (cyan, green). In contrast to the DD reactivity/S-factor shown in Fig. ~\ref{fig1}, substantial discrepancies between ICF-inferred numbers and expected from accelerator data are observed.}
\label{fig2}
\end{figure}

In contrast, inferring the D$^{3}$He reactivity, and subsequently S-factor using the method described in Ref. ~\cite{Casey2017}, relative to DD using the \textit{0D model} has generated contradictory results for compressive implosions ~\cite{KabadiThesis2022}. Fig. ~\ref{fig2} shows the D$^{3}$He reactivity inferred relative to DT using the \textit{0D model} for a set of shock-driven, DT$^{3}$He-gas-filled ICF implosions at the OMEGA laser facility ~\cite{Boehly1997}, described in detail in Sec. ~\ref{sec2}. Also shown are the S-factors inferred from these reactivity measurements along with the S-factor from Ref. ~\cite{KabadiThesis2022} overlaid with accelerator-measured S-factors from Ref. ~\cite{Xu2013}. Significant discrepancies are observed. This may impact the feasibility of using the D$^{3}$He-implosion platform for bound and/or plasma screening studies ~\cite{CaseyFrontPhys2023} as well as for implosion-based nuclear astrophysics-relevant reactivity measurements in general, and needs to be understood.

\begin{figure}
 \centering
        \includegraphics[width=0.5\textwidth]{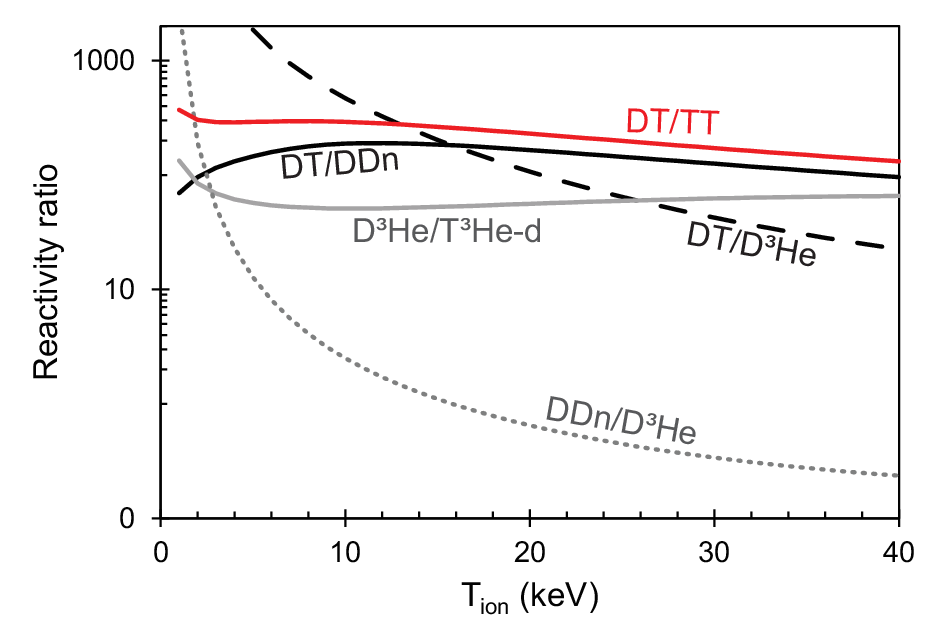}
 \caption{Reactivity ratios for reactions as indicated in the figure, using Bosch and Hale parameterizations ~\cite{BoschHale1992} for DD, DT and D$^{3}$He, and ENDF/B-VII.0 ~\cite{Chadwick2006} for TT and T$^{3}$He. Note that the reactivity ratio is slowly varying for DT/TT, DT/DDn and D$^{3}$He/T$^{3}$He over the T$_{ion}$ range of interest, suggesting limited impact of profile effects on measured yield ratios for these reactions.}
\label{fig3}
\end{figure}

Several possible mechanisms have been proposed for explaining anomalous yield ratios. These include non-hydrodynamic and multi-ion effects such as species stratification ~\cite{Amendt2010, Amendt2011, Inglebert2014}, interspecies thermal disequilibrium ~\cite{KabadiDecoupling2021, Rinderknecht2015}, and deviations from the Maxwellian assumption ~\cite{Molvig2012, Kagan2015, FetschPRL2026, FetschPoP2025}. If the fuel ion velocity distributions cannot be described by the standard Maxwellian formalism, then the typically assumed relationships between neutron spectrum width and T$_{ion}$ ~\cite{Brysk1973, Ballabio1998} as well as between T$_{ion}$ and reactivity ~\cite{BoschHale1992} break down ~\cite{Crilly2022}. This can have broad implications including for scaling of the results of current high-performing ICF experiments to future inertial confinement fusion (IFE) facilities ~\cite{Fetsch2026}. Measuring yield ratios from various types of ICF implosions is a useful tool for assessing the importance of these types of effects. However, before invoking non-hydrodynamic explanations for yield ratios appearing to be anomalous, there is at least one hydrodynamic effect that must also be considered: the impact of variations in T$_{ion}$ and density in space and time in an implosion, coupled with different T$_{ion}$ dependence of the reactivities of different reactions, henceforth referred to as profile effects. Fig. ~\ref{fig3} shows the reactivity ratios for standard sample pairs of reactions as a function of T$_{ion}$, with reactivities taken from Bosch and Hale ~\cite{BoschHale1992} for DD, DT and D$^{3}$He, and from ENDF/B-VII.0 ~\cite{Chadwick2006} for TT and T$^{3}$He. In the context of Figs. ~\ref{fig1} and ~\ref{fig2}, it is interesting to note that the DT/DD reactivity ratio is relatively flat as a function of T$_{ion}$, while the ratios for DT/D$^{3}$He and DD/D$^{3}$He vary by orders of magnitude over a relatively limited range of T$_{ion}$.

The impact of profile effects on reactivity ratios has been previously discussed, including in Ref. ~\cite{Casey2017}, where the authors show that the \textit{0D model} should be expected to be valid assuming 

\begin{equation}
\frac{\delta^2R}{\delta T^2}\frac{1}{R}\sigma^2_T<<1,
\label{eq3}
\end{equation}

where R is the reactivity ratio and $\sigma$$^2_T$ the T$_{ion}$ variance. This suggests that if either the second derivative of the reactivity ratio \textit{or} the T$_{ion}$ variance is sufficiently low, the uniform assumption of the \textit{0D model} is sufficient. The good agreement between \textit{0D model}-inferred and expected DD reactivities seen in Fig. ~\ref{fig1} is thus not surprising given the slowly varying DT/DD reactivity ratio as seen in Fig. ~\ref{fig3}. Kabadi et al. ~\cite{KabadiPoP2021} develop a Taylor expansion to second order in the reactivity ratio and finds that this model predicts yield ratios inferred from a simple implosion model to within a few percent; Crilly et al. ~\cite{Crilly2026} show that such a reactivity-expansion model can reproduce data within experimental uncertainty for a range of assumed T$_{ion}$ variances. The question remains, can the impact of hydrodynamic profiles effects be corrected for to allow inference of an unknown reactivity from a measured reactivity ratio and/or isolate the impact of non-hydrodynamic effects?

In this paper, post-processing of 1D radiation-hydrodynamic HYADES simulations is used to address the impact of profile effects on yield ratios for the DD, DT, D$^{3}$He and T$^{3}$He reactions from the shock-driven, DT$^{3}$He-gas-filled implosions at OMEGA shown in Fig. ~\ref{fig2}. The paper is organized as follows. Sec. ~\ref{sec2} describes the reference OMEGA experiment. In Sec. ~\ref{sec3}, the HYADES simulations are described and analyzed to infer impacts of profile effects, including proposing a simple model to (partially) correct for these effects when inferring reactivity from yield ratios. Sec. ~\ref{sec4} tests the simple correction model on data. Finally, Sec. ~\ref{sec5} concludes the paper.

\section{Experimental test case}\label{sec2}
Implosions with DT$^{3}$He gas fill, and hence four measurable nuclear yields, provide an interesting test case for studying the impact of profile effects and/or non-hydrodynamic effects on yield ratios. Here, a set of ten thin-glass-shell, DT$^{3}$He-gas-filled implosions with configuration parameters as summarized in Table ~\ref{tab1} are examined. All were imploded with all 60 OMEGA laser beams using SG5 phase plates and distributed polarization rotator smoothing, but not using smoothing by spectral dispersion, delivered in a 0.6 ns square laser pulse. 

\begin{table}
\caption{Experimental configuration parameters for the T$^{3}$He-gas-filled SiO$_{2}$ capsule implosions shown in Fig. ~\ref{fig2}. Note that the uncertainty in the fraction of deuterium (f$_{D}$) in the fuel is estimated to be at least $\pm$50$\%$.}
\centering
\begin{tabular}{c c c c c c c c}
\hline
Shot & Laser energy (kJ) & OD ($\mu$m) & wall ($\mu$m)	& Partial $^{3}$He pressure (atm) & f$_{d}$ & f$_{t}$ & f$_{3He}$ \\
\hline
73594 & 16.8 & 977.2 & 3.1 & 3.16 & 1.0\% & 67.9\% & 31.1\% \\
73595 & 16.5 & 976.7 & 3.0 & 3.19 & 1.0\% & 67.6\% & 31.3\% \\
73597 & 16.4 & 972.2 & 3.1 & 3.45 & 1.0\% & 66.0\% & 33.0\% \\ 
73598 & 16.6 & 981.3 & 3.0 & 7.88 & 0.7\% & 46.3\% & 53.0\% \\
73599 & 16.1 & 980.5 & 3.0 & 8.03 & 0.7\% & 45.9\% & 53.4\% \\
73600 & 15.3 & 979.9 & 3.0 & 7.76 & 0.7\% & 46.7\% & 52.6\% \\
73603 & 16.0 & 991.4 & 3.0 & 0.82 & 1.3\% & 88.1\% & 10.5\% \\
73605 & 16.6 & 985.0 & 2.9 & 0.80 & 1.3\% & 88.3\% & 10.3\% \\
73607 & 16.4 & 984.5 & 3.0 & 0.85 & 1.3\% & 87.9\% & 10.8\% \\
73608 & 16.5 & 984.2 & 3.3 & 0.84 & 1.3\% & 87.9\% & 10.7\% \\
73611 & 16.5 & 979.3 & 2.9 & 7.63 & 0.7\% & 47.1\% & 52.2\% \\
\hline
\end{tabular}
\label{tab1}
\end{table}

The goal with these implosions was to use a sufficiently low D content in the fuel for D$^{3}$He proton and T$^{3}$He yields to be of comparable magnitude and hence easily measurable using charged particle diagnostics ~\cite{GatuJohnson2023}, and for the TT yield to be measurable using neutron time-of-flight (nTOF) detectors ~\cite{Forrest2012, Glebov2004, Glebov2014} without excessive contamination from the decaying tail of the preceding DT peak. The $^{3}$He fill content was varied with the intent of varying the relative intensity of the drivers behind species stratification as predicted by Kagan et al. ~\cite{Kagan2014}. Unfortunately, the quest for low D content resulted in a very large uncertainty (at least $\pm$50$\%$) in the resulting D content. This means that the only yield ratio that can practically be used for assessing impact of profile and/or non-hydrodynamic effects is the ratio that cancels out the D fraction, i.e., DT/D$^{3}$He. Results from inferring the D$^{3}$He reactivity and S-factor from the DT/D$^{3}$He yield ratio and the measured DT T$_{ion}$ from these implosions are shown in Fig. ~\ref{fig2}. A significant discrepancy is observed, as discussed in Sec. ~\ref{sec1}. Ideally, these results should have been compared to reactivities inferred from the DT/TT and D$^{3}$He/T$^{3}$He yield ratios; given the more slowly varying reactivity ratios for those two reaction pairs as shown in Fig. ~\ref{fig3}, the impact of profile effects should have been minimal. Future experiments with DT$^{3}$He gas fill minimizing the uncertainty in the fuel fractions would be very interesting in this context.

All measurement results from the implosions are summarized in Table ~\ref{tab2}. Note that the yield uncertainties presented in Table ~\ref{tab2} represent the uncertainty in the yield measurement only and do not consider the uncertainty in f$_D$. The DT T$_{ion}$ is the 'apparent T$_{ion}$' as inferred from the measured width of the DT neutron spectrum ~\cite{Brysk1973, Ballabio1998}; this means that it will be inflated by any turbulent or radial "uniform" flows in the experiment ~\cite{GatuJohnson2016, Murphy2014}, which must be considered when comparing with simulations (see Sec. ~\ref{sec3.2}). 

\begin{table}
\caption{Measurement results for the T$^{3}$He-gas-filled SiO$_{2}$ capsule implosions shown in Fig. ~\ref{fig2}. Note that the TT yields have been corrected by a factor 1.48x compared to the values measured in 2014 considering a recently identified calibration issue ~\cite{Stanley2026}.}
\centering
\begin{tabular}{l c c c c c c c}
\hline
Shot & T$_{ion}$ (keV) & Y$_{DT}$ (X10$^{11}$) & Y$_{TT}$ (X10$^{11}$) & Y$_{D3He}$ (X10$^{9}$)	& Y$_{T3He}$ (X10$^{9}$) & BT (ps) & BW (ps) \\
\hline
773594 & 14.4 $\pm$ 0.5 & 10.6 $\pm$ 0.5 & 3.0 $\pm$ 0.3 & 3.6 $\pm$ 0.4 & 3.9 $\pm$ 0.4 & 883 & 186 \\
73595 & 14.1 $\pm$ 0.5 & 16.7 $\pm$ 0.8 & 4.4 $\pm$ 0.5 & 3.8 $\pm$ 0.4 & 4.3 $\pm$ 0.4 & 852 & 195 \\
73597 & 14.4 $\pm$ 0.5 & 14.3 $\pm$ 0.7 & 3.9 $\pm$ 0.4 & 4.4 $\pm$ 0.8 & 4.6 $\pm$ 0.5 & 833 & 182 \\
73598 & 12.7 $\pm$ 0.5 & 5.5 $\pm$ 0.3 & 1.4 $\pm$ 0.2 & 3.1 $\pm$ 0.3 & 3.1 $\pm$  0.3 & 882 & 178 \\
73599 & 12.1 $\pm$ 0.5 & 7.3 $\pm$ 0.4 & 1.9 $\pm$ 0.2 & 3.4 $\pm$  0.3 & 3.4 $\pm$  0.3 & 855 & 184 \\
73600 & 12.0 $\pm$ 0.5 & 6.1 $\pm$ 0.3 & 1.6 $\pm$ 0.2 & 2.8 $\pm$  0.3 & 2.7 $\pm$  0.3 & 887 & 185 \\
73603 & 16.6 $\pm$ 0.5 & 8.7 $\pm$ 0.4 & 2.5 $\pm$ 0.3 & 1.2 $\pm$  0.1 & 1.2 $\pm$  0.1 & 897 & 185 \\
73605 & 17.3 $\pm$ 0.5 & 19.9 $\pm$ 1.0 & 6.1 $\pm$ 0.7 & 2.0 $\pm$  0.4 & 2.4 $\pm$  0.2 & 845 & 193 \\
73607 & 16.3 $\pm$ 0.5 & 17.9 $\pm$ 0.9 & 5.4 $\pm$ 0.6 & 2.0 $\pm$  0.2 & 2.1 $\pm$  0.2 & 862 & 176 \\
73608 & 11.6 $\pm$ 0.5 & 16.2 $\pm$ 0.8 & 4.4 $\pm$ 0.5 & 1.0 $\pm$  0.1 & 1.0 $\pm$  0.1 & 963 & 193 \\
73611 & 13.3 $\pm$ 0.5 & 7.0 $\pm$ 0.4 & 1.9 $\pm$ 0.2 & 3.3 $\pm$  0.4 & 3.6 $\pm$  0.4 & 871 & 185 \\
\hline
\end{tabular}
\label{tab2}
\end{table}

\section{Using HYADES to test impact of hydrodynamic effects on yield ratios}\label{sec3}
To assess the expected impact of hydrodynamic profile effects on the DT$^{3}$He-gas-filled implosions described in Sec. ~\ref{sec2}, a set of radiation-hydrodynamic simulations were run using the 1D HYADES code ~\cite{Larsen1994}. Note that there is plenty of evidence in the literature to suggest that HYADES simulations will not capture all the physics at play in these implosions (see, e.g., ~\cite{Rygg2007, Kim2021, KabadiDecoupling2021, GatuJohnson2024, Rinderknecht2015, Rosenberg2014,Sio2019, Sio2022, Kabadi2026}); the motivation for using HYADES is to intentionally isolate the impact of hydrodynamic profile effects only. One shot with each $^{3}$He partial pressure was selected for closer interrogation: 73595 with $\sim$3 atm $^{3}$He, 73599 with $\sim$8 atm $^{3}$He and 73605 with $\sim$0.8 atm $^{3}$He. From the simulations, the T$_{ion}$ variance can be directly calculated; evaluating the Bosch-Hale-parameterized reactivity ratios around the fusion-product-emission-weighted (henceforth referred to as burn-averaged) T$_{ion}$ from the simulation, the metric in Eq. ~\ref{eq3} is also inferred. The thus simulated DT burn-averaged T$_{ion}$, T$_{ion}$ variance, and Eq. ~\ref{eq3} metric for the three shots are summarized in Table ~\ref{tab3}. The T$_{ion}$ variance is calculated as $<$T$_{ion}^2$$>$-$<$T$_{ion}$$>^2$, burn-averaged assuming the Bosch and Hale parameterizations for the DT and D$^{3}$He reactivities. Note that the values of the Eq. ~\ref{eq3} metric are $<$1 for all three cases, and highest for the case with the lowest DT T$_{ion}$ and $\sigma^2_{DT}$, suggesting a dominant impact of $\frac{R_2}{R}$.

\begin{table}
\caption{HYADES-simulated burn-averaged DT and D$^{3}$He T$_{ion}$, DT and D$^{3}$He T$_{ion}$ variance and the Eq. ~\ref{eq3} metric calculated from the HYADES output using the DT T$_{ion}$ variance $\sigma^2_{DT}$, with the reactivity ratio and its second derivative for D$^3$He/DT evaluated around the DT T$_{ion}$.}
\centering
\begin{tabular}{l c c c c c}
\hline
Shot DT T$_{ion}$ (keV) & DT T$_{ion}$ (keV) & D$^{3}$He T$_{ion}$ (keV) & $\sigma^2_{DT}$ & $\sigma^2_D3He$ & $\frac{R_2}{R}\sigma^2_{DT}$ \\
\hline
73595 & 21.6 & 28.8 & 60.0 & 174 & 0.41 \\
73599 & 17.3 & 27.9 & 62.7 & 246 & 0.63 \\
73605 & 25.9 & 32.1 & 72.4 & 126 & 0.34 \\
\hline
\end{tabular}
\label{tab3}
\end{table}

\subsection{Impact of profiles in space and time}
\begin{figure}
 \centering
        \includegraphics[width=1.0\textwidth]{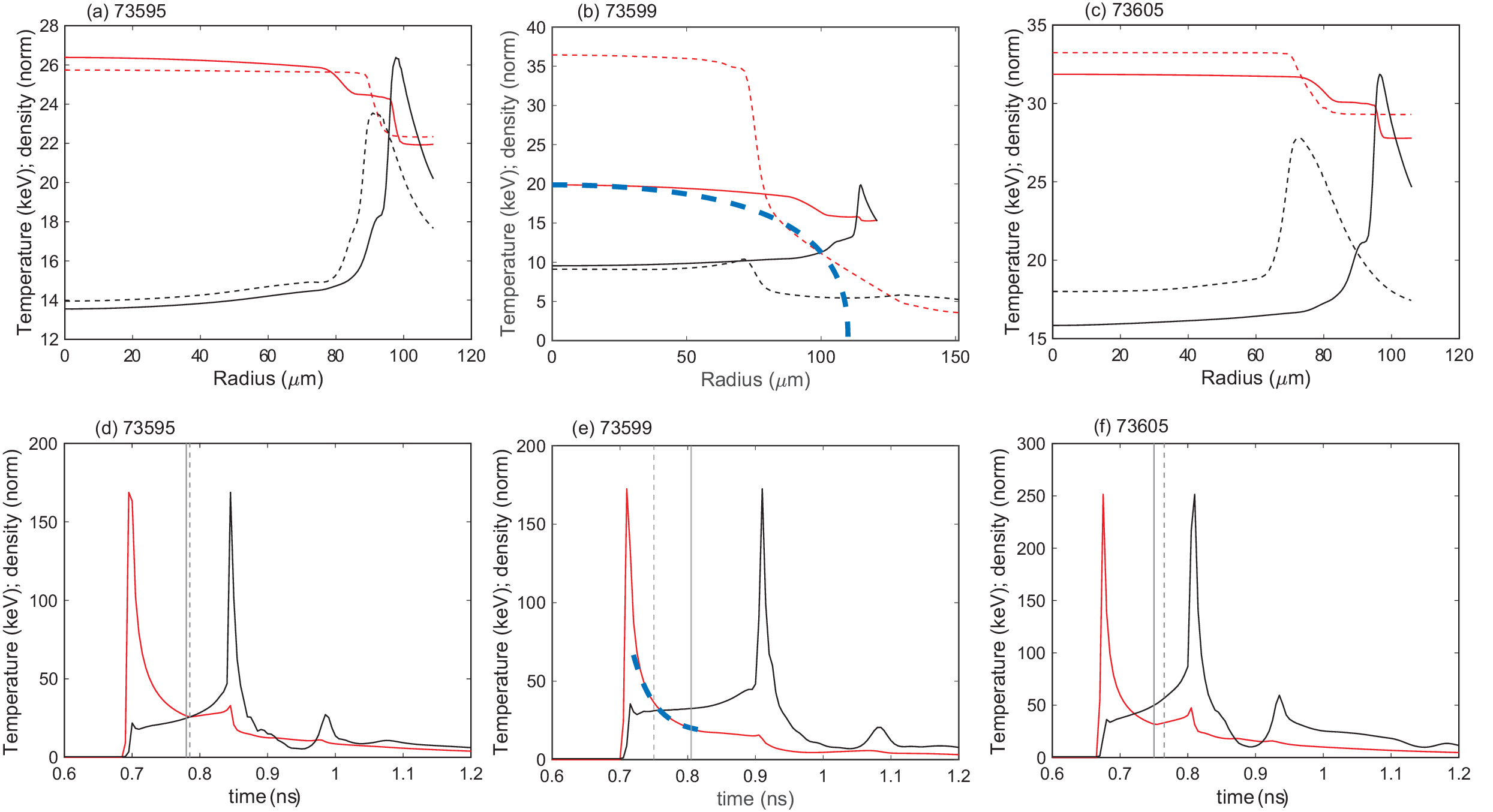}
 \caption{(a,b,c) HYADES-simulated radial T$_{ion}$ (red) and ion number density (black) profiles at the times of peak DT (solid) and D$^{3}$He (dashed) emission, shown in the gas region only for shots 73595, 73599 and 73605. (d,e,f) HYADES-simulated T$_{ion}$ (red) and ion number density (black) time history for the inner-most radial bin for the same shots, with the time of peak DT emission indicated with a solid vertical line and the time of peak D$^{3}$He emission with a dashed vertical line. The number densities are shown normalized to the peak T$_{ion}$ value at the time of peak DT emission for each case. The thick dashed blue curves overlaid on the radial T$_{ion}$ profile in panel (b) and the temporal T$_{ion}$ profile in panel (e) for shot 73599 represent the shapes of the model profiles used in Sec. ~\ref{sec3.3} to 'correct' for profile effects.}
\label{fig4}
\end{figure}

As an illustration of the variation of T$_{ion}$ and density in space and time in these implosions, Fig. ~\ref{fig4} shows the radial absolute T$_{ion}$ and normalized density profiles at the times of peak DT and D$^{3}$He emission, respectively, as well as the time evolution of the central (radius=0 $\mu$m) absolute  T$_{ion}$ and normalized density profiles with these two emission times indicated. For the two implosions with lower Eq. ~\ref{eq3} metric numbers as calculated in Table ~\ref{tab3}, peak DT and D$^{3}$He emission occur close in time, while for the case with the highest metric (shot 73599), they are substantially more separated in time. A large shift in the peak T$_{ion}$ value between the two emission times studied can also be seen for this shot; as can be seen in Fig. ~\ref{fig3}, the DT/D$^{3}$He reactivity ratio will change dramatically across this range of T$_{ion}$.

\begin{figure}
 \centering
        \includegraphics[width=1.0\textwidth]{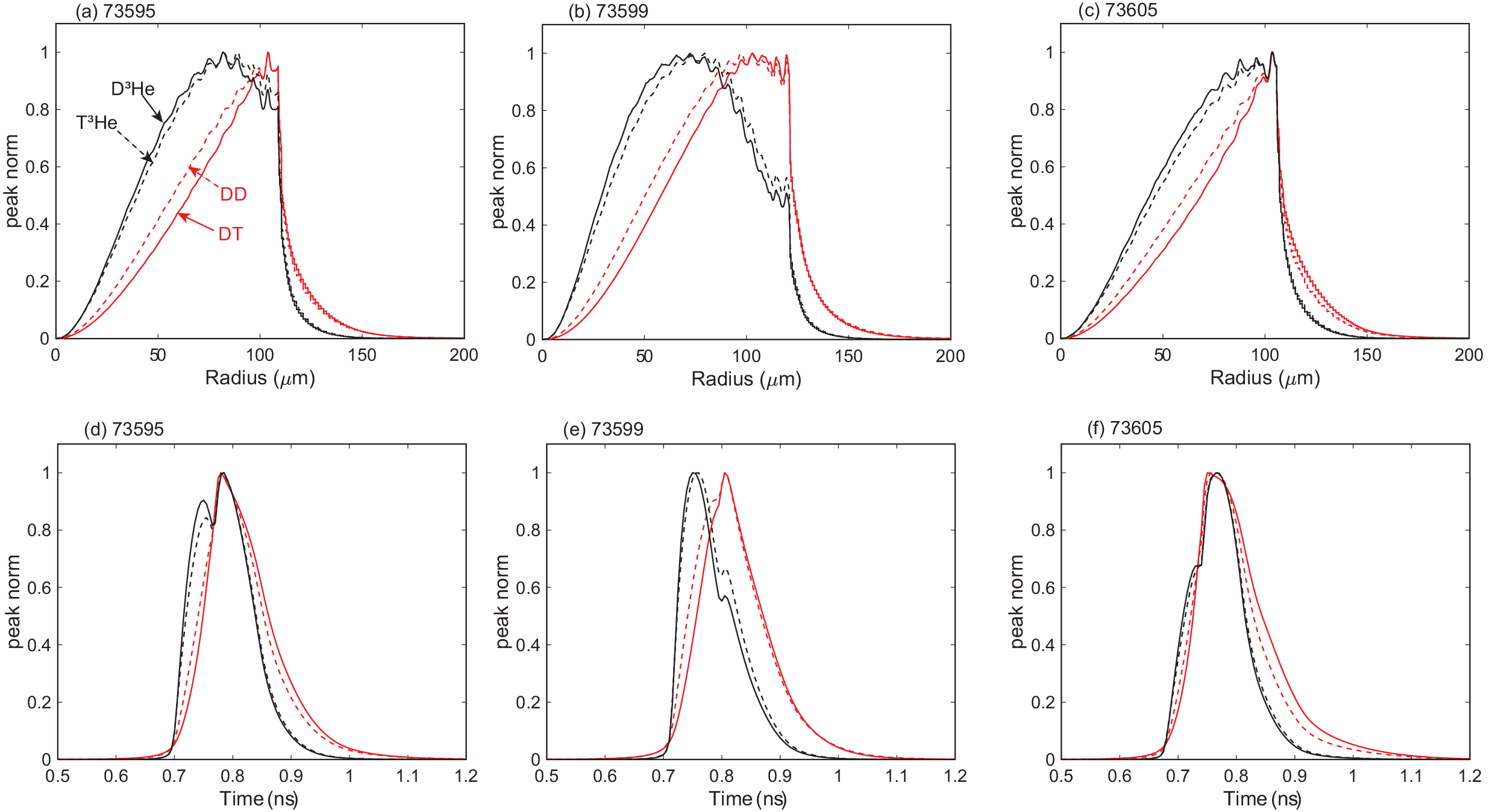}
 \caption{HYADES-simulated burn-averaged (a,b,c) radial emission profiles and (d,e,f) temporal emission profiles (also referred to as burn histories) for shots 73595, 73599 and 73605. D$^{3}$He profiles are shown in solid black, T$^{3}$He in dashed black, DD in dashed red and DT in solid red. Note that the time of peak emission in panels (d,e,f) corresponds to the vertical lines in Fig. ~\ref{fig4}; as can be seen, these times do not directly correspond with the mean emission times in each case.}
\label{fig5}
\end{figure}

To demonstrate the impact of these variations on the relative emission, Fig. ~\ref{fig5} shows the spatially and temporally burn-averaged emission profiles as obtained by post-processing HYADES outputs for four reactions: DD, DT, and D$^{3}$He (using the Bosch-Hale reactivity parameterization) and T$^{3}$He (using ENDF/B-VII.0). As can be expected from inspection of Fig. ~\ref{fig3}, the profiles for DD and DT relatively close follow each other, as do the profiles for D$^{3}$He and T$^{3}$He. This suggests that the \textit{0D model} may apply well for these pairs of reactions. On the other hand, the difference in both the spatial and temporal burn-averaged profiles are substantial \textit{between} the two pairs of reactions, suggesting that applying the \textit{0D model} to pairs such as DT/D$^{3}$He would not work as well.

\subsection{Synthetic T$_{ion}$}\label{sec3.2}
\begin{figure}
 \centering
        \includegraphics[width=0.5\textwidth]{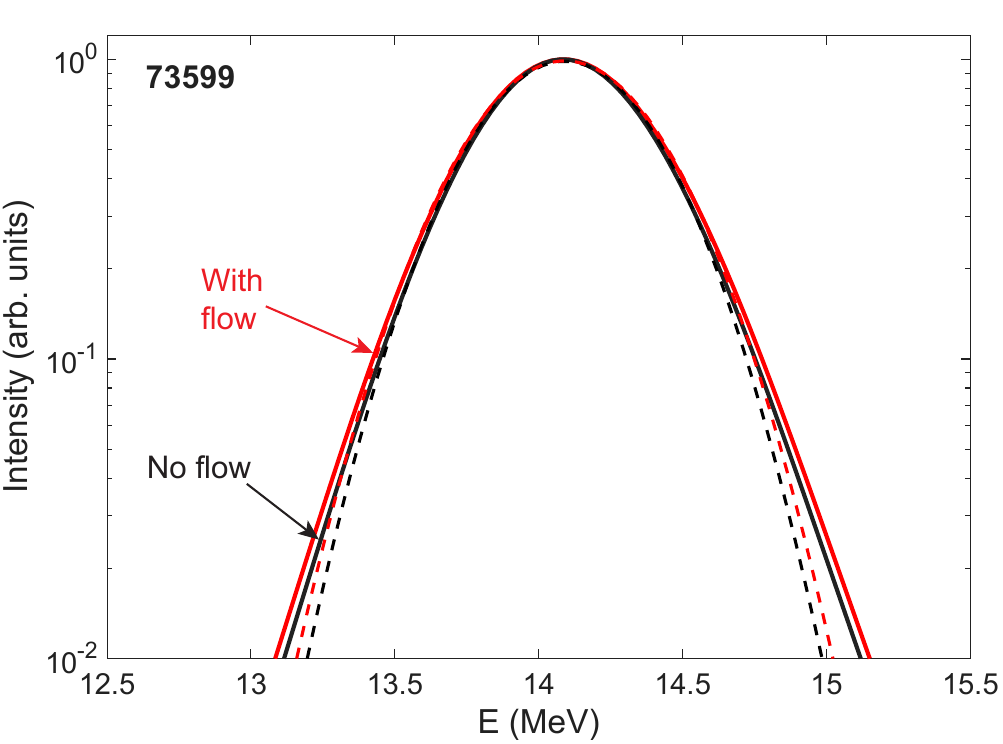}
 \caption{Synthetic neutron spectra inferred from the HYADES simulations of shot 73599 with considering radial flow (solid red curve) and without considering radial flow (solid black curve). A synthetic T$_{ion}$ is inferred from these spectra by fitting a Gaussian in each case (dashed curves). Results from such fits for all three shots and for DT and D$^{3}He$ T$_{ion}$, respectively, are summarized in Table ~\ref{tab4}. Inferring the simulated T$_{ion}$ from synthetic neutron spectra with flows considered provides the most direct comparison possible to experimentally inferred T$_{ion}$.}
\label{fig6}
\end{figure}

To determine whether hydrodynamic profile effects can be corrected for when studying yield ratios from ICF implosions, it is critical to consider what quantities can actually be measured in practice. As mentioned in Sec. ~\ref{sec2}, T$_{ion}$ in an ICF implosion is inferred from the width of measured neutron spectra assuming Maxwellian ion velocity distributions ~\cite{Brysk1973, Ballabio1998}. To emulate such a measurement, the HYADES simulations described here were post-processed to generate synthetic neutron spectra, again assuming Bosch-Hale reactivities. In these calculations, the spectra consist of summed contributions from each simulation volume with relative normalization set by each volume's calculated fusion product emission. To demonstrate the impact of radial flows, the analysis was done in two ways: considering and not considering the impact of HYADES-simulated radial flows on the resulting spectra. Fig. ~\ref{fig6} shows the flow and no-flow spectra calculated for shot 73599 as an example, along with Gaussian fits to these synthetic spectra used to infer synthetic T$_{ion}$. Note that both the flow and no-flow spectra show signatures of broader tails than expected from the Gaussian fit (kurtosis) as well as more tail on the high-energy end of the spectrum (skew). T$_{ion}$ inferred from the synthetic HYADES neutron spectra are summarized in Table ~\ref{tab4}. Note that these numbers, not unexpectedly, differ somewhat from the straight burn-averaged numbers given in Table ~\ref{tab3}. The impact of flow is of order a keV or more for all cases studied; interestingly, the numbers with flow are seen to more closely match the straight burn-averaged numbers in Table ~\ref{tab3}.

\begin{table}
\caption{T$_{ion}$ as inferred from Gaussian fits to synthetic DT neutron and D$^{3}$He proton spectra generated by post-processing HYADES simulations, with and without including flow broadening when generating the synthetic spectra.}
\centering
\begin{tabular}{l c c c}
\hline
Synthetic HYADES T$_{ion}$ (keV) & Shot 73595 & Shot 73599 & Shot 73605 \\
\hline
DT no flow & 15.39 & 19.78 & 23.79 \\
DT with flow & 16.69 & 21.53 & 25.93 \\
D$^{3}$He no flow & 23.37 & 26.19 & 30.48 \\
D$^{3}$He with flow & 24.28 & 27.48 & 32.14 \\
\hline
\end{tabular}
\label{tab4}
\end{table}

\subsection{Correcting for profiles in space and time}\label{sec3.3}
\begin{figure}
 \centering
        \includegraphics[width=0.7\textwidth]{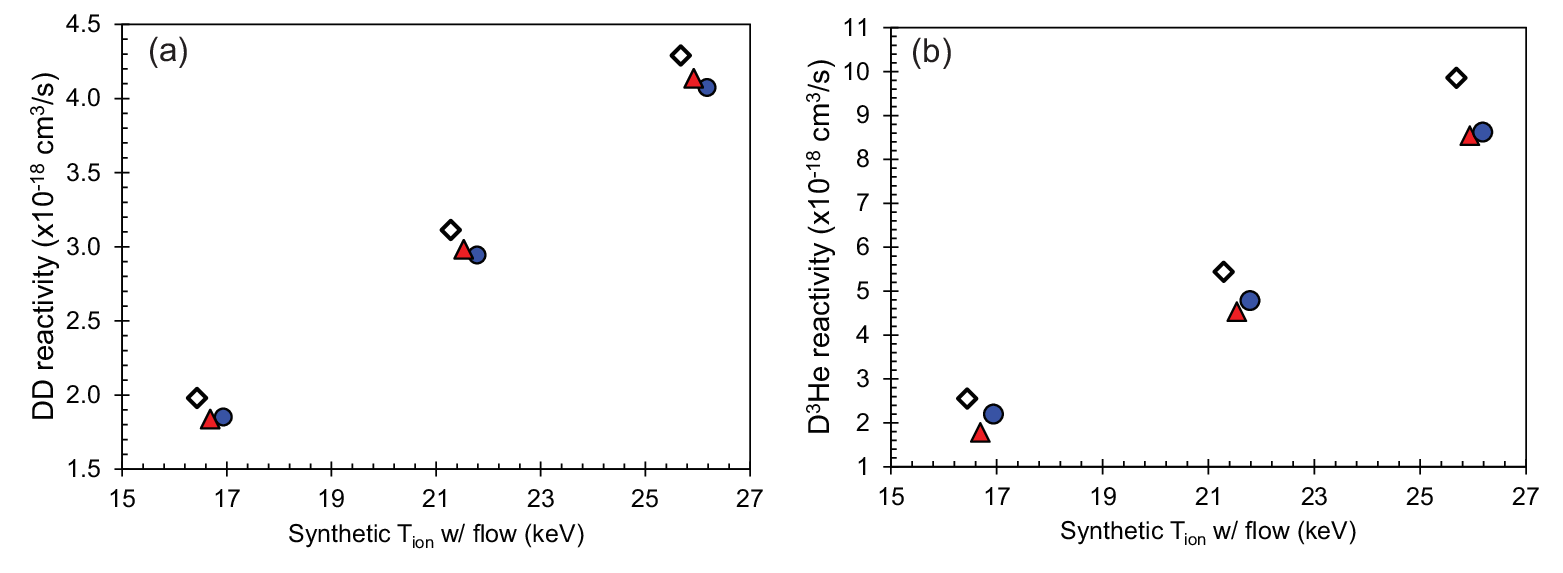}
 \caption{Reactivity for (a) the DD and (b) the D$^{3}He$ reactions at the synthetic T$_{ion}$ inferred from neutron spectra obtained by post-processing HYADES-simulations considering radial flow for shots 73595, 73599 and 73605. The red triangles represent the "true" Bosch-Hale value calculated at the assumed DT T$_{ion}$, the hollow diamonds the results of applying the \textit{0D model} to HYADES output, and the blue circles the result of attempting to correct for profiles using assumed profile shapes constrained by 'measured' DT T$_{ion}$ as described in the text. The points are artifically separated in T$_{ion}$ for clarity.}
\label{fig7}
\end{figure}

Knowing that spatial and temporal profiles will impact different reactions differently, it is now time to revisit the question about whether measured yield ratios can be used to infer an unknown reactivity, and hence S-factor. Ideally, it should be possible to make the inference based on measurable quantities only. In terms of T$_{ion}$, this means using the spectrum-inferred quantity including flow broadening. Using the Bosch and Hale parameterized reactivities ~\cite{BoschHale1992}, a "true" reactivity for the DD and D$^{3}$He reactions at the spectrum-inferred synthetic T$_{ion}$ from the HYADES simulations can be straightforwardly calculated. The \textit{0D model} (Eq. \ref{eq2}) can similarly be applied to calculate reactivity values from the HYADES-simulated DT/D$^{3}$He and DT/DD yield ratios at the synthetic T$_{ion}$. Fig. ~\ref{fig7} shows that this, as expected, gives a relatively good match (within 8$\%$ for the three example simulations studied here) for the DD reactivity, when calculated at the flow-broadened DT T$_{ion}$ inferred from synthetic neutron spectra. For the D$^{3}$He case on the other hand, the discrepancy ranges from 15$\%$-43$\%$ for the three examples. Clearly, the \textit{0D model} is insufficient when the two reactions under study differ significantly in their dependence on T$_{ion}$. This is unsurprising given the significant differences in the burn-averaged profiles for DT and D$^{3}$He seen in Fig. ~\ref{fig5}, and given the large difference in both burn-averaged (Table ~\ref{tab3}) and spectrum-inferred (Table ~\ref{tab4}) T$_{ion}$ for the two reactions. While the D$^{3}$He yield is generated at the D$^{3}$He T$_{ion}$ on average, the DT yield is generated at the DT T$_{ion}$ on average. Using the \textit{0D model} at the DT T$_{ion}$ will necessarily shift the D$^{3}$He reactivity inferred from the yield ratio above the 'expected', since the D$^{3}$He yield is higher than it would have been if the reaction happened at the DT T$_{ion}$ on average. (Equivalently, evaluating the \textit{0D model} at the D$^{3}$He T$_{ion}$ would necessarily shift the points \textit{below} the 'expected' from Bosch-Hale at the D$^{3}$He T$_{ion}$.)

Earlier work to correct for profile effects on yield ratios ~\cite{KabadiPoP2021, Crilly2026} take the reactivities as known and expand the reactivity ratio to second order, finding agreement with expected yield ratios for a simple implosion model to within a few percent ~\cite{KabadiPoP2021} or within some reasonable range of T$_{ion}$ variance ~\cite{Crilly2026}. Assuming the goal is to infer an unknown reactivity from the measured yield ratio, this approach is insufficient. A path for going beyond the \textit{0D model} is to use measured data to constrain assumed density and temperature profiles in space and time, and find the unknown reactivity parameterization that minimizes the function 

\begin{equation}
\frac{Y_{D3He}}{Y_{DT}} - \frac{\iint f_{3He}n^{2} <\sigma v(T_{ion})>_{D3He}dVdt}{\iint f_{T}n^{2} <\sigma v(T_{ion})>_{DT}dVdt}.
\label{eq4}
\end{equation}

Here, the D$^{3}$He-to-DT yield ratio is used as an example, but the formalism is straightforward to adapt for other reaction pairs. Note that n$_i$=f$_i$n, where f$_i$ is the atomic fraction of an ion species in the fuel; in the case of D$^{3}$He-to-DT, f$_{D}$ cancels out (assuming that it's constant throughout the implosion, which is the standard hydrodynamic assumption). 

This method has been tested by applying it to the HYADES simulation output yields. For this test, $<$$\sigma$v(T$_{ion}$)$>$$_{DT}$, the yield ratio, and the fuel fractions f$_{T}$ and f$_{3He}$ or f$_{D}$ are taken to be known from the simulations, while parameterizations for $<$$\sigma$v(T$_{ion}$)$>$$_{D3He}$ and $<$$\sigma$v(T$_{ion}$)$>$$_{DD}$, respectively, are fitted by minimizing the function in Eq. ~\ref{eq4} over assumed density and temperature profiles in space and time. The radial profiles proposed by Betti et al. in Ref. ~\cite{Betti2001} are used, along with an exponentially decaying normalization in time with a decay constant of 1/32 and varying about 3.5x in amplitude (selected based on inspection of the simulated central T$_{ion}$ traces shown in ~\ref{fig4}). The shapes of these assumed spatial and temporal T$_{ion}$ profiles are overlaid on the simulated profiles in Fig. ~\ref{fig4} for reference. The density profiles are assumed to vary inversely with the T$_{ion}$ profiles consistent with the isobaric assumption in Ref. ~\cite{Betti2001}; the absolute normalization cancels out in the ratio. 

The profile amplitudes are constrained by fitting to ensure they match the simulation-inferred DT T$_{ion}$ with flow (Table ~\ref{tab3}), assuming the Bosch-Hale-parameterized DT reactivity. The same parameterization form that is used by Bosch and Hale, with five free parameters each for the DD and D$^{3}$He reactions, is used in the fit, and the resulting reactivity is calculated at the simulated DT T$_{ion}$ with flow by plugging the inferred parameter values into the parameterization. The minimization is done using the scipy \textit{$optimize.differential\_evolution$} function, and repeated a few times to test stability of the fit; the range spanned by the repeats is shown as error bars in Fig. ~\ref{fig7} (which are smaller than the markers in most cases). Using this simple model, the blue points in  Fig. ~\ref{fig7} are obtained. The percentage deviations compared to the Bosch-Hale reactivities at the DT T$_{ion}$ with flow are summarized in Table ~\ref{tab5} for both the \textit{0D model} and the profile-corrected model (Eq. ~\ref{eq4}). The profile corrected numbers represent an improvement over the \textit{0D model} in every case. As should be expected from the discussion above, it is more challenging to accurately back out the reactivity for D$^{3}$He than for DD, and it is hardest for shot 73599, with the largest simulated T$_{ion}$ variance.

While the simple profile correction model does a good overall job for DD, there is clearly room for further improvement; in fact, a better model would be \textit{required} to correct for profile effects when attempting to infer the D$^{3}$He reactivity in cases such as for example shot 73599. Future work should focus on developing an improved model fully constrained by measured data that could more accurately reproduce the "true" reactivities for relevant test cases. One concern with the radial distribution model used in the simple test case presented here is that it was developed for cryogenically layered ICF implosions; as can be seen in Fig. ~\ref{fig4}b, the radial shape is not a great fit for these exploding pusher implosions. An improved model likely also needs to consider radial flow.

\begin{table}
\caption{Percentage differences between the Bosch-Hale (BH) ~\cite{BoschHale1992} calculated reactivities at the DT T$_{ion}$ with flow vs the \textit{0D model} and the profile-corrected model (Eq. ~\ref{eq4}) as illustrated in Fig. ~\ref{fig7}.} 
\centering
\begin{tabular}{l c c c c}
\hline
Shot & \textit{0D model} (DD) & prof. corr model (DD) & \textit{0D model} (D$^{3}$He) & prof. corr model (D$^{3}$He) \\
\hline
73595 & 4.4 $\%$ & -1.2 $\%$ & 20 $\%$ & 5.5 $\%$ \\
73599 & 7.8 $\%$ & 0.8$\%$ & 43 $\%$ & 23 $\%$ \\
73605 & 3.7 $\%$ & -1.4$\%$ & 15 $\%$ & 0.9 $\%$ \\
\hline
\end{tabular}
\label{tab5}
\end{table}

\subsection{Feasibility of inferring T$_{ion}$(t) from the time-dependent yield ratio}
\begin{figure}
 \centering
        \includegraphics[width=1.0\textwidth]{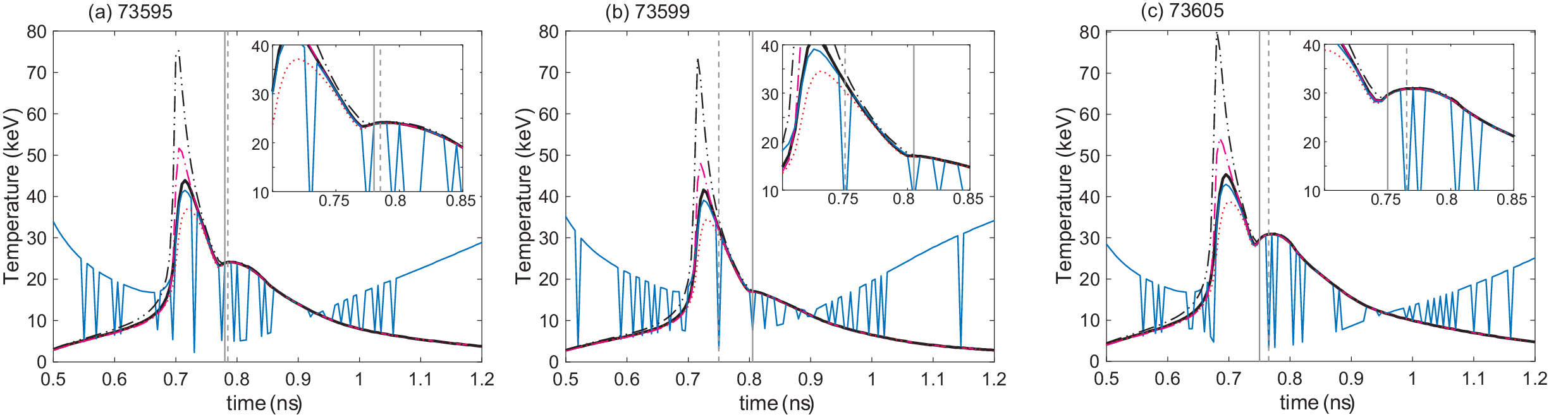}
 \caption{Time-resolved T$_{ion}$ as inferred from the HYADES-simulated time-resolved D$^{3}$He-to-DT (solid black curve) and DT-to-DD (solid blue curve) yield ratios for shots (a) 73595, (b) 73599 and (c) 73605, shown together with the time-evolving, spatially burn-averaged D$^{3}$He (dash-double dot black), DD (dash-dot magenta) and DT (dotted red) T$_{ion}$. The time of peak DT emission is indicated with a solid vertical line and the time of peak D$^{3}$He emission with a dashed vertical line in each panel. Each sub-panel also includes an inset with a zoom-in around the peak emission times for clarity. Note that the DT-to-DD yield-ratio-inferred T$_{ion}$ comes out jagged because of the degeneracy caused by the peak in this reactivity ratio at T$_{ion}$~11.7 keV as seen in Fig. ~\ref{fig3} (the inference was done using MATLAB's interp1 function with a "nearest" keyword).}
\label{fig8}
\end{figure}

Related to the idea of inferring reactivities from yield ratios, there is a long-standing proposal to use the time-resolved ratio of the emissions of two nuclear reactions to infer time-resolved T$_{ion}$(t) (see, e.g., Ref. ~\cite{SioThesis2018}). It is straightforward to use the HYADES simulations discussed here to also address the feasibility of this proposal. In this case, the time-resolved emission ratio Y$_{DD or D3He}$(t)/Y$_{DT}$(t), the reactivity ratio, and the fuel ion ratios are taken to be known, and the density is assumed to cancel out. T$_{ion}$ at each time is taken to be the number that satisfies

\begin{equation}
\frac{Y_{DD or D3He}(t)}{Y_{DT}(t)} = \frac{f_{D or 3He} }{f_{T}}R(T_{ion}),
\label{eq5}
\end{equation}

where R is the reactivity ratio. In Fig. ~\ref{fig8}, T$_{ion}$(t) inferred in this way from the HYADES-simulated DD/DT and D$^{3}$He/DT emission histories, respectively, are contrasted to the spatially burn-averaged T$_{ion}$(t) from the simulation for D$^{3}$He, DT and DD. Also overlaid in the plots are the peak emission times for DT and D$^{3}$He, for reference. Inspecting these plots, the first obvious thing to note is that there is a degeneracy in T$_{ion}$ inferred from the DD/DT ratio in this way. This degeneracy, which is due to the peak in the reactivity ratio for these two reactions (see Fig. ~\ref{fig3}) is what gives rise to the 'jagged' structures in the DD-to-DT-inferred T$_{ion}$(t) in Fig. ~\ref{fig8}. Imposing a smoothness requirement in the analysis could easily fix the jaggedness, but with only these two emission rates available, it may be hard to distinguish between the two possible solutions. The second interesting feature of the plots in Fig. ~\ref{fig8} is the large difference between T$_{ion}$(t) inferred in different ways early on in the implosion. This begs the question of what 'true' T$_{ion}$ really is, when it changes so dramatically across space and time during the implosion. On the other hand, given that the nuclear emission mostly happens well after this peak of wildly varying T$_{ion}$, this may not be a big concern. During the time of simulated nuclear emission for shots 73595 and 73605, the different methods for inferring T$_{ion}$(t) agree quite well, likely because of the relatively flat simulated radial profiles (compare Fig. ~\ref{fig4}). On the other hand, at the time of peak D$^{3}$He emission for shot 73599, there is still a significant difference between the different methods, suggesting that using the emission ratios to infer T$_{ion}$(t) may work well for some implosion types but not for others.

\section{Testing profile corrections on measured data}\label{sec4}
\begin{figure}
 \centering
        \includegraphics[width=0.7\textwidth]{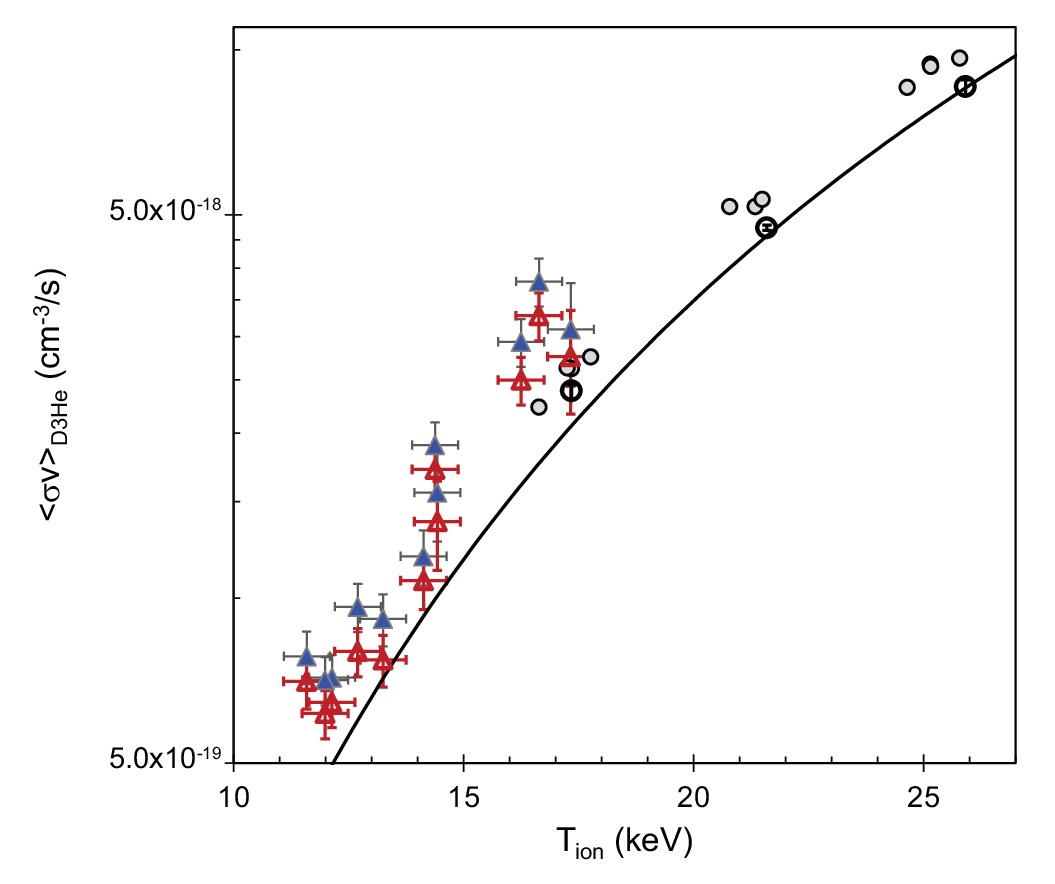}
 \caption{D$^{3}$He reactivity inferred from the DT and D$^{3}$He yields and measured DT T$_{ion}$ for the implosions summarized in Table ~\ref{tab2} using the \textit{0D model} (blue filled triangles) and the profile correction model (Eq. ~\ref{eq4}; red hollow triangles). Also shown are the \textit{0D model}-inferred reactivities for the HYADES simulations of the same implosions, calculated at the burn-averaged (not spectrum-inferred) DT T$_{ion}$ in each case (black filled circles), as well as the reactivities inferred using the profile correction model for HYADES simulations of shots 73595, 73599 and 73605 (black hollow circles; note that these were also inferred at the burn-averaged DT T$_{ion}$ for easy comparison to the non-corrected case, not using the spectrum-inferred DT T$_{ion}$ like in Fig. ~\ref{fig7}). All calculated reactivities are contrasted to the Bosch-Hale parameterization for the D$^{3}$He reactivity (solid black line). Results from simulation and data all fall above the 'expected' line, although the data appears further from the line than the simulations, possibly suggesting that more than just hydrodynamic profile effects impact the reactivity inference in the case of the measurements.}
\label{fig9}
\end{figure}

With the profile correction methods thus tested on simulation output and found to correct reasonably well for the hydrodynamic profile effects in all cases except for the inference of the D$^{3}$He reactivity for shot 73599, it is interesting to compare how the same methods apply to experimental data. This is done by using the measured DT-to-D$^{3}$He yield ratios, T$_{ion}$, and fuel ion ratios for the shots summarized in Table ~\ref{tab2}. In Fig. ~\ref{fig9}, the D$^{3}$He reactivities inferred in this way are contrasted to 'expected' from Bosch-Hale as well as to the same calculation for post-shot HYADES simulations of all these implosions, and to \textit{0D model}-inferred reactivities for all cases. Note that for the simulated examples in Fig. ~\ref{fig9}, the burn-averaged DT T$_{ion}$ is used instead of the better DT T$_{ion}$ inferred from synthetic neutron spectra considering flows. (This is simply because generating the synthetic neutron spectra for all eleven implosions was deemed excessively time-consuming.)

Inspecting Fig. ~\ref{fig9}, it is immediately obvious that the simple 1D HYADES simulations do not accurately reproduce measured T$_{ion}$ for this set of implosions. That said, comparable trends in the \textit{0D model}-inferred reactivities are seen for the experiment and simulation, with both sets of points rising significantly above the Bosch-Hale expected line. Using the profile correction model, reasonable agreement with expected is again seen for the simulations for shots 73595 and 73605, while the model only partially corrects for profile effects for shot 73599 (compare Fig. ~\ref{fig7} and Table ~\ref{tab5}). The measurement points also move substantially closer to 'expected' with the profile correction model applied. However, the majority of the profile-corrected measurement points fall further above the line than all corrected simulation points, possibly suggesting that more than just hydrodynamic profile effects impact the reactivity inference in the case of the measurements. This could include species separation, which would invalidate the constant fuel fraction assumptions, or thermal disequilibrium, which would invalidate using the same T$_{ion}$ for both the DT and  D$^{3}$He reactivities at each point in space and time. It could also include non-Maxwellian signatures in the fuel ion velocity distributions, which would invalidate both the determination of T$_{ion}$ from data and the assumed reactivity-T$_{ion}$ relationships. This underscores the importance of designing experiments aiming to isolate the impact of such effects.

\section{Conclusion and path forward}\label{sec5}
In this paper, a set of HYADES simulations of shock-driven, DT$^3$He-gas-filled implosions at the OMEGA laser are interrogated to demonstrate the impact of hydrodynamic profile effects on ratios of yields from different fusion reactions in ICF implosions. The analysis demonstrates that profile effects will significantly impact such yield ratios if the ratio of the two reactions' reactivities varies strongly with T$_{ion}$. This is shown to be the case for D$^{3}$He vs DT, but not for DD vs DT. 

The analysis demonstrates that hydrodynamic profile effects are critical to consider both when attempting to use yield ratios to infer impact (if any) of non-hydrodynamic effects in ICF implosions, and when using the ICF platform to measure the reactivity (hence S-factor) for a nuclear reaction relative to that of a well-known reference reaction. As discussed in the introduction, both of these lines of study have garnered broad interest in the field. In particular, recent work suggests that non-Maxwellian ion velocity distributions may be prevalent in both shock-driven ~\cite{Mannion2023} and cryogenically layered ~\cite{Hartouni2023} ICF implosions. If this holds true, then the standard, Maxwellian-based reactivity and T$_{ion}$ scalings break down ~\cite{Crilly2022}, making this an important topic of investigation both for scaling toward inertial fusion energy (IFE) (see, e.g., ~\cite{Fetsch2026}) and for using the ICF platform for measuring the S-factor of nuclear reactions relevant to nuclear astrophysics, including unique proposed studies of plasma screening ~\cite{CaseyFrontPhys2023}. A kinetic mix mechanism ~\cite{Reichelt2025} observed in shock-driven OMEGA implosions and predicted in simulations to also occur for layered implosions has been proposed as a source of such non-Maxwellian ion velocity distributions; this hypothesis is being investigated in ongoing targeted experiments at the OMEGA laser.

The paper proposes a method constrained by experimental data for correcting for hydrodynamic profile effects when inferring the reactivity of one reaction relative to that of a well-known reference reaction. In the examples presented, a simple profile model is tested using HYADES simulations and found to provide good corrections for the profile effects in DD vs DT, but insufficient correction for D$^{3}$He vs DT. Improved profile parameterizations should be tested as a next step. The model is also applied to OMEGA DT$^3$He-gas-filled implosions, with larger differences observed relative to expected compared to the HYADES examples, possibly suggesting impact of non-hydrodynamic effects in the experiments. In addition to the non-Maxwellian effects proposed above, this could also include species separation or thermal disequilibration between the different ion species.

%
%

\ack{The authors would like to thank Bob Frankel and Ernie Doeg for processing of the CR-39 data used in this study. This material is based in part upon work supported by the Department of Energy [National Nuclear Security Administration] University of Rochester “National Inertial Confinement Program” under Award Number(s) DE-NA0004144 and by the U.S. Department of Energy, Office of Science, Office of Fusion Energy Sciences, under Award Number DE-SC0024306. This work is performed under the auspices of the U.S. Department of Energy by Lawrence Livermore National Laboratory under Contract DE-AC52-07NA27344, document release number: LLNL-JRNL-2026245-DRAFT.}

\roles{M. Gatu Johnson: Conceptualization (lead), Formal analysis (lead), Data curation (lead), Funding acquisition, Writing - original draft; B. Appelbe: Software (equal), Methodology (equal); C. Forrest: Formal analysis (supporting); N. Kabadi: Software (equal), Methodology (equal); C. Yeamans: Data curation (equal); and A. Zylstra: Methodology (equal); Formal analysis (equal); J. Frenje: Resources (equal).}

\data{The data that support the findings of this study are available from the corresponding author upon reasonable request.}

\bibliographystyle{unsrtnat}
\bibliography{bibtex}

\end{document}